# Beyond performance: selecting fit-for-purpose large language models for materials research

Syeda Kinza Fatima[a], Kangming Li[a]

[a] Physical Science and Engineering Division, King Abdullah University of Science and Technology, Thuwal, Saudi Arabia

Large language models are increasingly used in materials science and chemistry, but selecting a suitable model requires more than comparing task performance. Scientific usefulness also requires valid, repeatable responses at an acceptable realized cost. Here, we examine how these factors shape model choice across scientific tasks. We introduce COSTA, a Cost-aware Scientific Task Assessment framework that jointly evaluates scientific performance, model response validity, repeatability, token use and realized inference cost across different prompting configurations. We evaluate 23 models from five provider families and multiple price ranges on four established benchmarks comprising five scientific tasks. The results reveal different model selection patterns. In some tasks, even the strongest LLM configurations remain less accurate than established task-specific methods, showing that an LLM is not always the appropriate choice. In others, low-cost models perform nearly as well as the best performing models at substantially lower cost, while the more expensive models provide only a small improvement in performance. In some tasks, higher-cost configurations primarily improve constraint adherence rather than the main task score. In-context learning changes the preferred performance-cost configuration in some cases, but its effects vary across tasks and models. Greater token use does not consistently improve performance and advertised token prices do not reliably predict realized cost. The evaluations are integrated into a dynamic leaderboard designed to incorporate new models, updated prices, and additional scientific tasks. COSTA therefore provides a practical framework for informed model selection across scientific tasks and workflows.

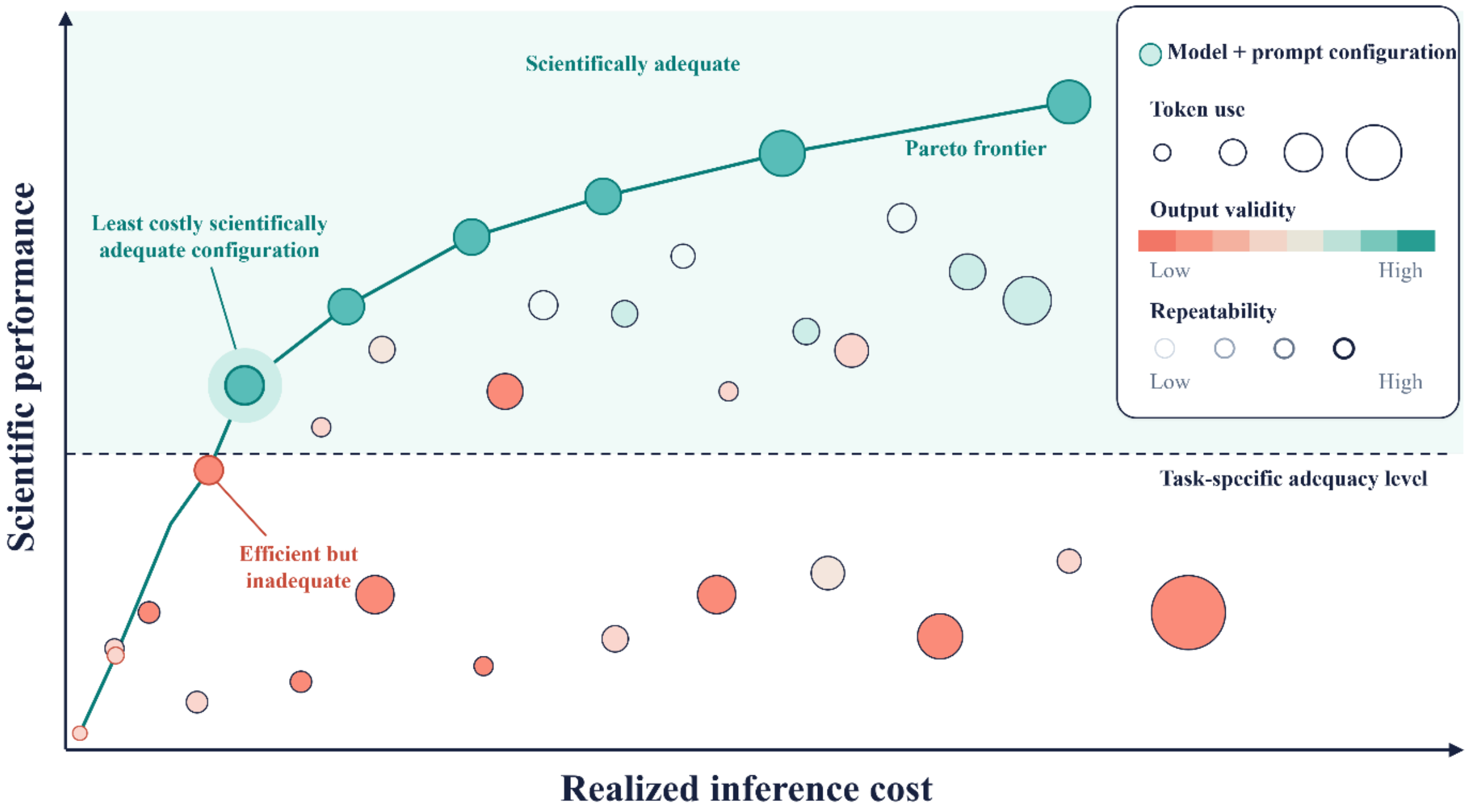

# 1. Introduction

Large language models (LLMs) are increasingly being explored in materials science and chemistry as tools that can support scientific discovery by connecting natural language understanding with domain specific research tasks. Rather than serving only as general chat systems, LLMs are now being applied to literature mining[1], chemical information extraction[2–4], molecular and materials property prediction[5], synthesis planning[6,7], and research workflow automation[8–10]. Their use in scientific domains also requires careful evaluation because model outputs may suffer from hallucination[11], weak numerical reliability[12], limited chemical validity[13], and poor reproducibility[14]. Systematic evaluation is therefore needed to determine whether a model is scientifically useful, reliable, and practical for a particular research workflow.

Several domain specific benchmarks and leaderboards have been developed for data-driven materials science and chemistry[4,15–21]. In materials science, earlier platforms such as Matbench established standardized evaluation for machine learning models on materials-property prediction tasks, providing an important foundation for reproducible model comparison[22]. Although it was not developed specifically for LLMs, individual Matbench tasks have since been used to evaluate LLM-based materials-property prediction. More recent benchmarks extend standardized evaluation to LLM knowledge and reasoning[5]. MaScQA evaluates undergraduate-level materials-science knowledge[17], while MSQA and MatSciBench assess more advanced reasoning across multiple materials-science subfield[18,23]. In chemistry, ChemBench provides a systematic framework for evaluating chemical knowledge and reasoning in LLMs[21], while newer benchmarks such as FGBench[20] and QCBench[19] focus on more specialized abilities, including functional group level molecular property reasoning and quantitative chemistry problem solving. These benchmarks provide rigorous evaluation of specific capabilities or related task families.

Evaluation beyond task performance has also received increasing attention. Related work in materials science has evaluated LLM performance and robustness across domain-specific question answering and property prediction, revealing sensitivity to input perturbations and the selection of in-context examples[24]. HELM provides standardized, multi-metric evaluation across diverse language-model scenarios, including robustness, fairness, and efficiency[25], while HAL evaluates agent systems across multiple benchmarks and records performance, execution cost, and agent logs[26]. Cost-of-Pass combines accuracy and inference cost into the expected monetary cost of obtaining a correct solution[27], and MedHELM applies broad multi-task evaluation to clinical workflows[28]. Within more focused settings, LitXBench reports both accuracy and cost for experimental information extraction[29], OckBench evaluates accuracy and token efficiency in reasoning and coding[30], and SimulCost measures task success and computational cost in physics-simulation workflows[31]. These studies establish important approaches to multi-task, multi-metric, and cost-aware evaluation. However, they address general applications, other scientific domains, or individual scientific capabilities rather than heterogeneous task types across materials science and chemistry.

To address this gap, this work develops a standardized Cost-aware Scientific Task Assessment framework (COSTA) for heterogeneous scientific task types in materials science and chemistry drawn from applications in which LLMs are currently used or increasingly being explored. COSTA brings generation, prediction, reasoning, and information extraction applications into a unified evaluation workflow. It evaluates 23 models spanning different price ranges from five providers across four representative benchmarks comprising five scientific tasks and jointly measures scientific performance, task-specific output validity, reliability, realized inference cost, and token use under specified prompting configurations. Rather than ranking models by performance alone, the proposed leaderboard evaluates both scientific accuracy and realized inference cost, allowing models to be compared through a performance-cost Pareto analysis. The analysis interprets scientific performance using task-specific metrics and relevant baselines before using cost to compare competitive configurations. It also treats in-context learning as an intervention, allowing the evaluation to determine whether adding examples makes a lower cost model more competitive or increases token use and cost without providing sufficient performance improvement. This approach identifies models that provide the most effective trade-off between accuracy, reliability, validity, and expense, offering a more practical basis for selecting LLMs for scientific workflows. The results first examine model performance across the selected task classes and then analyze how model rankings change when inference cost is included through Pareto front comparisons. The resulting evaluations are integrated into a dynamic leaderboard designed to incorporate new model versions, updated prices, and additional scientific tasks, providing a continuously updated and more complete view of model suitability across materials science and chemistry workflows.

# 2. Methods

## 2.1. Benchmarks evaluation

Four published benchmarks were evaluated, covering five scientific tasks across four representative classes including PV600 for perovskite band gap extraction from scientific text in the extraction class[31]; SynthGPT for precursor selection for a target inorganic compound in the generation class[7]; Matbench Steels for steel yield strength prediction from chemical composition in the prediction class[22]; and FGBench for qualitative and quantitative molecular property reasoning in the reasoning class[20]. The original task definitions and primary evaluation metrics were retained. Performance was measured using F1 score for perovskite band gap extraction, top-5 accuracy for precursor selection, mean absolute error (MAE) for steel yield strength prediction, accuracy for qualitative molecular property reasoning, and root mean square error (RMSE) for quantitative molecular property reasoning. Additional task-specific measures, including valid response rate and allowed precursor compliance, were recorded where relevant. Model responses were parsed and scored using the task-specific evaluators. Invalid outputs were handled according to the task metric. Results were reported as the mean and sample standard deviation across repeated runs. A model or prompting configuration was considered pareto optimal when no alternative achieved equal or better task performance at an equal or lower mean inference cost, with a strict improvement in at least one dimension. Pareto frontiers were calculated across all providers, within the OpenAI and GLM model families, and across the combined zero shot and ICL settings.

## 2.2. Reliability and failure mode analysis

Model reliability was examined using output validity, scientific errors, and repeatability. Output validity was calculated as the proportion of responses that could be parsed and processed by the task evaluator. We also examined task-specific errors, including false-positive extractions for PV600, the use of allowed precursors for SynthGPT, prediction errors for Matbench Steels, and performance at each reasoning level for the two FGBench tasks. For repeatability, we calculated the standard deviation across repeated runs separately for each model. For output validity, these standard deviations were averaged across models within each task. For scientific performance, the standard deviation was divided by the model’s mean performance to account for the different metrics used across tasks, and these relative values were then averaged within each task.

## 2.3. Models and provider execution

23 models from OpenAI, Anthropic, Gemini, Deepseek, and GLM were evaluated. The model set was selected to cover free, low-cost, medium-cost, and high-cost options, allowing performance-cost trade-offs to be examined across a broad pricing range. OpenAI, Anthropic, and Gemini models were evaluated using the providers’ batch APIs, and inference costs were calculated using the corresponding batch prices. Because batch processing was unavailable for Deepseek and GLM, these models were evaluated using asynchronous API calls.

## 2.4. Prompt construction and evaluation settings

A fixed benchmark specific prompt template was used for each task. The same task instructions, scientific inputs, and required output format were applied to all models within a benchmark, with only the formatting changes required by the corresponding provider API. All models were first evaluated under zero-shot conditions. For the zero-shot comparison, each model was evaluated on the same task data, consisting of 2,109 target compounds for precursor selection, 300 steel compositions for steel yield strength prediction, 250 questions in each reasoning task, and 600 passages for information extraction. Each model-task configuration was repeated three times, except for the two free GLM models, which were evaluated over ten runs to obtain more stable estimates of run-to-run variability. Only complete benchmark runs were included in the analysis. Performance and cost were calculated separately for each run and summarized using the mean and sample standard deviation.

ICL was evaluated only for models located on the corresponding global zero-shot Pareto frontier. The zero-shot results represented the $k=0$ condition. For the prediction task, the evaluated ICL settings contained $k=4$, 8, and 12 demonstrations. For the two reasoning tasks, the evaluated settings contained $k=2$, 4, and 6 demonstrations. Each ICL configuration was repeated five times. Prediction demonstrations were selected from the benchmark training data. For the reasoning tasks, demonstrations were selected from the same question category as the target query. The selected demonstrations were kept fixed across repeated runs.

## 2.5. Token and cost accounting

Input, output, cached input and total token usage were collected from provider metadata where available. The cost of each request was calculated using the model-specific token prices in effect at the time of evaluation. Request costs were then summed across the complete benchmark test set to obtain the realized inference cost for each model and prompting configuration. For OpenAI, Anthropic, and Gemini, the reported costs were based on batch API pricing. For Deepseek and GLM, the reported costs were based on standard API pricing because the evaluations were executed through asynchronous calls. Free GLM endpoints were assigned a measured inference cost of zero under the evaluated pricing conditions.

# 3. Results and discussion

## 3.1. Cost-aware Scientific Task Assessment framework

To define the scientific scope of the COSTA evaluation framework, we first established criteria for selecting suitable benchmarks that reflect useful applications of LLMs in materials science and chemistry. Each benchmark was required to have reliable ground truth, support objective scoring, and represent a distinct type of scientific task. Applying these criteria, we selected four established benchmarks that provided five scientific tasks that cover generation, prediction, reasoning, and extraction**.** Fig. 1 summarizes these classes, the corresponding benchmark tasks, the model inputs and outputs, and their scientific uses.

The generation class is represented by the precursor selection task in SynthGPT, in which the models generate suitable precursor sets for synthesizing a target inorganic compound from a predefined list of candidates[6]. The prediction class is represented by the Matbench Steels task from the broader Matbench benchmark suite, where the models predicted the experimental yield strength of a steel alloy from its chemical composition[22]. The reasoning class is represented by two tasks from FGBench[20]. Both tasks require models to reason about the relationship between a change in molecular structure and the resulting change in a molecular property, rather than mapping a molecular structure directly to a property value. In the qualitative molecular property reasoning task, the models reason whether the property increases or decreases. In the quantitative molecular property reasoning task, they reason about the magnitude of that change. The questions cover three levels. Level 1 involves reasoning about one functional group modification, Level 2 involved reasoning about several interacting functional group modifications, and Level 3 involved reasoning about the differences between two complete molecules. The extraction class is represented by PV600, where the model extracted band gap values reported for a specified perovskite material from scientific text and returned an empty list when no valid value was present[32]. The selected tasks have different scientific purposes and evaluation methods. This allows COSTA to test different LLM capabilities and compare performance-cost trade-offs across various applications in materials science and chemistry. To evaluate these tasks across a broad range of model choices, we selected 23 models from five provider families spanning multiple pricing tiers. Given the rapid pace of model releases, 8 July 2026 was used as the model selection cut-off, and models released after this date were not included.

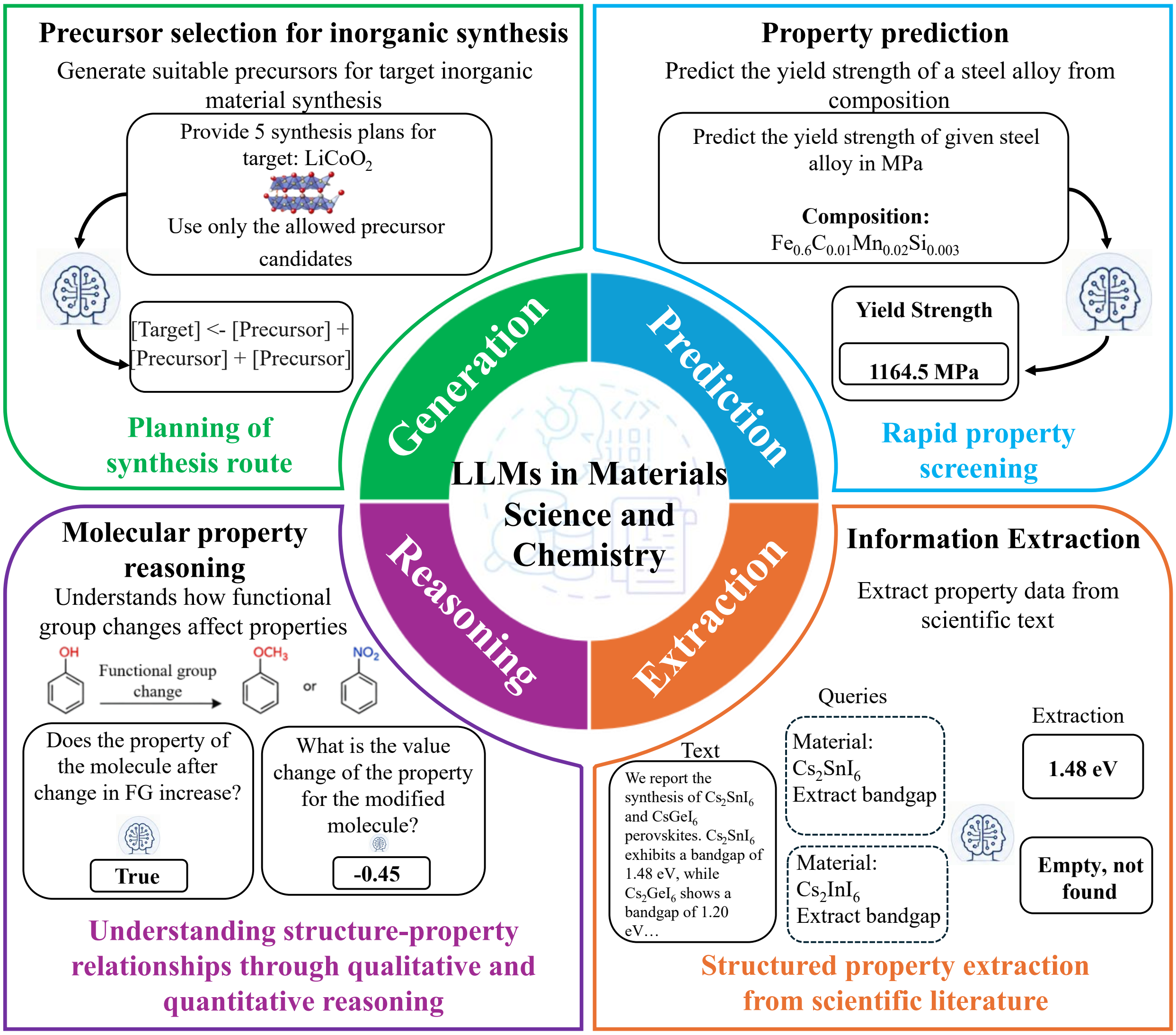

**Fig. 1** Representative scientific classes and benchmark tasks included in the COSTA evaluation framework.

The selected benchmarks are evaluated through the unified COSTA workflow shown in Fig. 2. The workflow begins with the experimental setup, where the benchmark elements and test settings are defined. For each benchmark, the elements include the task data, ground truth, and task evaluator. The test settings specify the selected models, prompting mode, and number of repeated runs.

During execution, the benchmark files are converted into model requests using either zero-shot or in-context learning prompts. These requests are sent to the selected models through their respective provider interfaces, and the returned model responses and usage information were collected.

The collected outputs are then processed through two evaluation paths. For performance evaluation, each model response is compared with the corresponding ground truth answer using the task evaluator defined for that benchmark. For cost tracking, the token usage returned with each response is combined with the corresponding model pricing to calculate the inference cost.

The performance and cost results are aggregated across repeated runs and stored in the results repository. The stored results are then analyzed for each task and used to update the leaderboard, allowing model performance and inference cost to be compared across the selected scientific benchmarks.

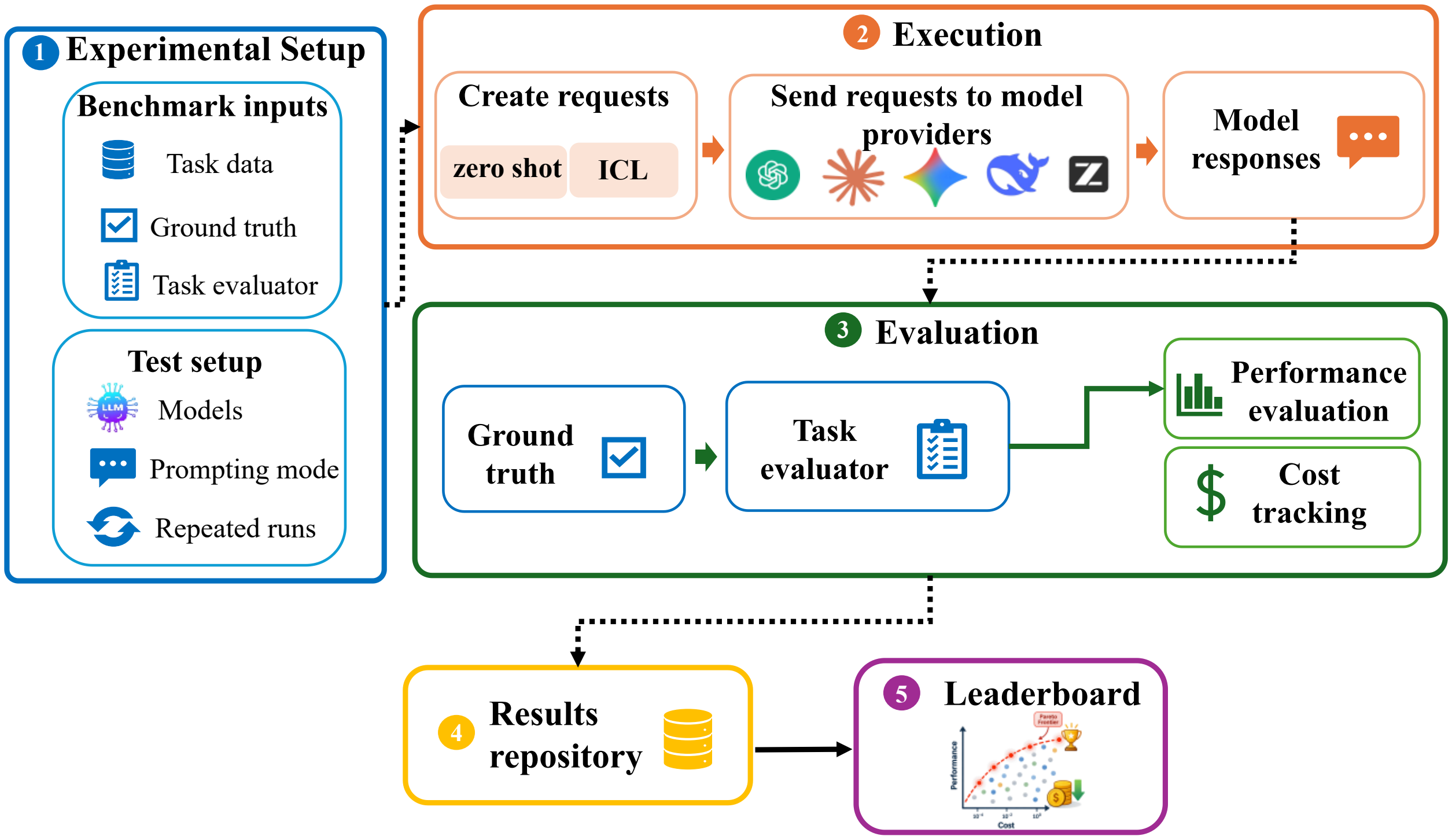

**Fig. 2** COSTA evaluation workflow.

## 3.2. Scientific performance and cost-efficient choices across tasks

Performance-cost trade-offs have different implications for practical use in research. The value of improved model performance depends on how the model response is used, the scale of the task, and the consequences of an incorrect result. These considerations determine the appropriate balance between performance and cost for each scientific application. Within the evaluated model set and pricing conditions, the five tasks exhibit different performance-cost trade-off, as shown by the Pareto frontiers in Fig. 3.

The precursor selection results show why model choice cannot be based on a single performance score, as models were strong in different ways. GLM 4.7 achieves the highest Top-5 accuracy of 83.8% (Fig. 3A), whereas GPT 5.5 achieves the highest Top-1 accuracy of 72.1% (Fig. S1). The Top-5 accuracy achieved by GLM 4.7 is close to but remains below the task-specific results reported by SynthGPT for Elemwise at 84.5% and fine-tuned GPT 3.5 at 86%[6]. However, performance alone does not show how reliably the models followed the task constraints. Although GLM 4.7 achieves the highest Top-5 accuracy, 5.5% of its generated plan used at least one precursor outside the allowed list. Claude sonnet maintains a similar Top-5 accuracy of 82.3% while reducing this error to 2.3%, and GPT 5.5 reduces it further to only 0.3%, with a Top-5 accuracy of 81.4%. These different strengths also come at very different costs. Moving from Deepseek V4 Flash to GLM 4.7 increases cost by about 23-fold and increases Top-5 accuracy by 11.7%, giving a large gain in scientific generation. Moving from GLM 4.7 to GPT 5.5 requires a further 8.1-fold increase in cost but did not improve the main performance metric. The main gain is stricter constraint following, with the proportion of out-of-list plans decreasing from 5.5% to 0.3%, an approximately 18-fold reduction. The generative class results offer several plausible model choices depending on whether stronger candidate generation, stricter constraint following, or better cost-efficiency is required.

Cost efficiency is meaningful only after task performance has been interpreted in its scientific context. When LLM performance remains close to a simple baseline or substantially below task-specific methods, a task-specific method may be more appropriate. Steel yield strength prediction represents this case. Among the zero-shot configurations, Claude Sonnet 4.6 achieves the lowest MAE of 228.7 MPa. Moving from Gemini 3.1 Flash lite to Claude Sonnet 4.6 reduces the MAE by 17.5% but requires an 11-fold increase in inference cost (Fig. 3B). Despite this improvement, the best zero-shot result is approximately the same as the 230 MPa MAE mean absolute deviation reported by Dunn et al., which can be seen as the MAE of a dummy model whose prediction is always equal to the mean value of the training data. In the same study, composition based Random Forest and Automatminer models achieved substantially lower MAEs of 104 and 95.2 MPa, respectively[22]. Although the evaluation procedures are not completely identical, this comparison suggests that the additional expenditure improves performance within the LLM set without making the best LLM competitive with established task-specific approaches. We therefore evaluated in-context learning on the Pareto optimal configurations as a targeted intervention to determine whether providing examples could change this conclusion. The resulting performance-cost trade-offs are discussed in the in-context learning section.

Chemical reasoning is important because a model should be able to predict how changes in chemical structure affect molecular properties. In the qualitative molecular property reasoning task, the model was asked to reason whether a property would increase or decrease after changing one functional group, changing several functional groups together, or comparing two complete molecules. FGBench reported that the best models answered approximately 70% of the questions correctly[20]. Although our evaluation used a smaller test set and result cannot be compared directly, five of the evaluated models exceed 85% accuracy and produced usable answers for every question, indicating strong performance in qualitative molecular property reasoning Fig. 3C). Gemini 3.1 Flash Lite is the least costly of the models with 87.6% accuracy.

GPT 5.5 achieves the highest accuracy of 89.6% but costs 34.7-fold more for this small improvement. Deepseek V4 Flash provides another performance-cost trade-off, achieving 81.9% accuracy at approximately one-sixth of the cost of Gemini 3.1 Flash Lite. Current models may therefore provide useful qualitative reasoning, however, they still struggle when several structural changes must be considered at the same time, as examined in the following failure analysis. We also tested in-context learning to determine whether examples could improve performance on these questions.

Quantitative molecular property reasoning is more difficult because the models had to predict the magnitude of a property change. FGBench reported RMSE values of approximately 0.4 - 1.7 for o3 mini across the quantitative reasoning tasks[20]. In our smaller test set, GLM-4.5-Flash achieves an RMSE of 1.127 and incurs no API charge under the pricing conditions evaluated, making it the least costly configuration, although several other models produce more accurate predictions. GLM-4-32B-0414-128K provides a better performance-cost balance, reducing the RMSE to 0.878 (Fig. 3D). GPT-5 achieves an RMSE of 0.775 at a further 9.8-fold increase in cost, while GPT-5.5 cost 4.3-fold more than GPT-5 and reduced the RMSE by less than 0.3%. As in qualitative molecular property reasoning, accounting for several simultaneous structural changes remained the principal scientific limitation and motivates the in-context learning experiments described below.

For information extraction, scientifically meaningful performance requires extracting target values while limiting incorrect extractions. Across all evaluated models, recall is consistently high (83.4 – 98.1%), whereas precision varies much more widely (48.3 – 87.5%), indicating that the main model performance difference between models lies in their ability to suppress false positives. For earlier LLMs, improving this balance often required an additional step. In the results reported by Sipilä et al.,[33] which used the same dataset, GPT 4o increased precision from 65.5% to 81.7% when a preselection step was used to identify passages likely to contain a valid value before extraction. Although QA-MatSciBERT reached slightly higher precision (87.5%), it had substantially lower recall (61.7%) making the LLM with a preselection step a stronger overall choice in terms of precision-recall balance. Although the evaluation protocols are not completely identical, the present results suggest that current LLMs can now achieve this balance more directly with several models exceeding 80% precision and 90% recall without a preselection step. Among the evaluated models, Gemini 3.1 Pro Preview provides the strongest overall extraction performance with an F1 score of 89.6%, 87.3% precision and 91.9% recall. For a substantially less costly alternative, GLM 4.7 achieves an F1 score of 86.5%, with 81.3% precision and 92.4% recall, while costing about 89% less than Gemini 3.1 Pro Preview (Fig. 3E).

The preferred configuration therefore depends on the scientific performance, output validity, and reliability required by the workflow, allowing the least costly suitable model to be selected rather than simply choosing the model with the highest score.

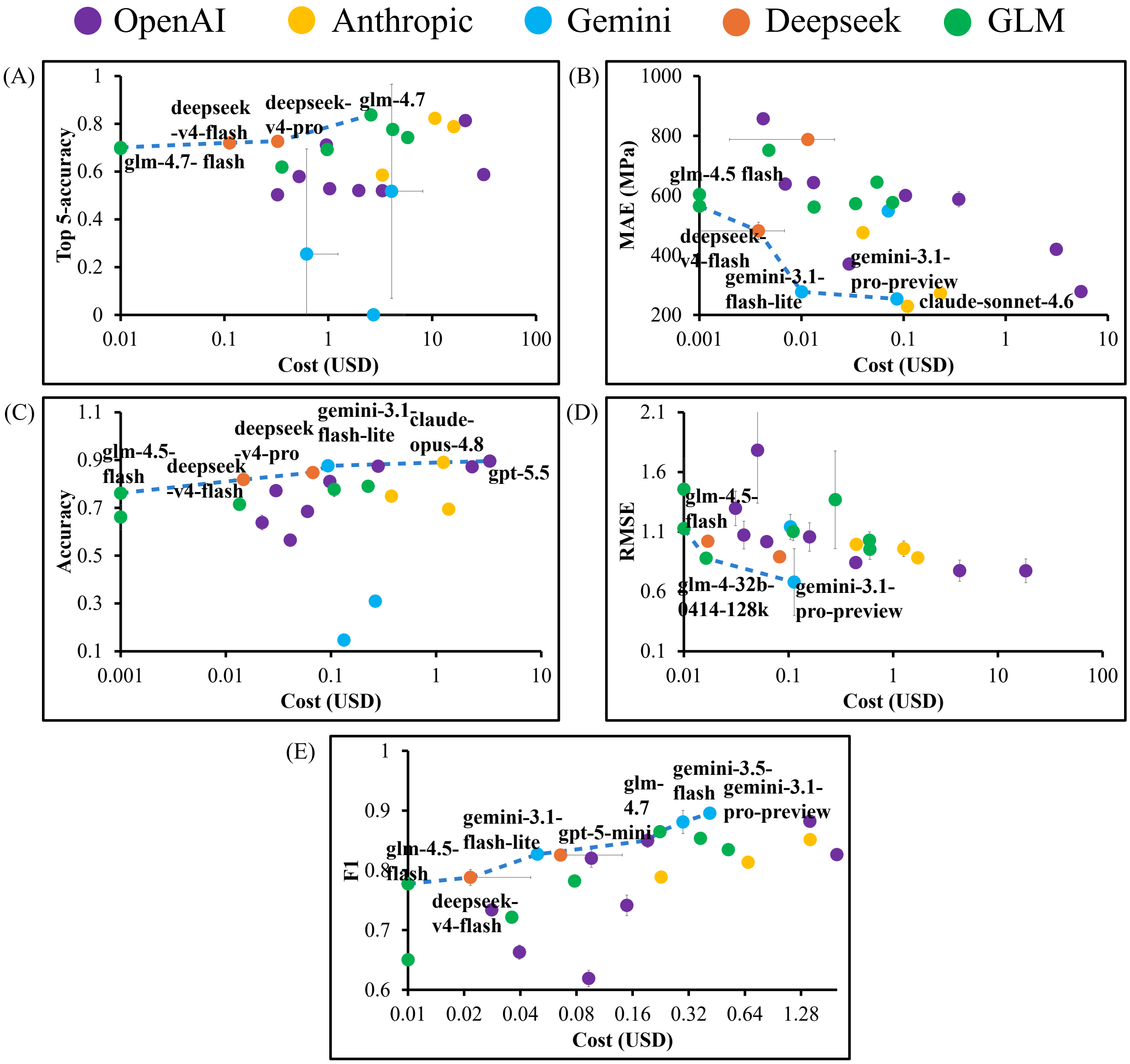

**Fig. 3** Performance-cost trade-offs across models and providers for the five scientific tasks. Mean task performance is plotted against mean inference cost on a logarithmic scale for (A) precursor selection for a target inorganic compound (B) steel yield strength prediction from chemical composition, (C) qualitative molecular property reasoning, (D) quantitative molecular property reasoning, and (E) perovskite band gap extraction from scientific text. The tasks represent the extraction, generation, prediction, and reasoning domains, with the reasoning domain containing two tasks. Results are averaged over three independent runs for models with non-zero API inference cost and ten independent runs for models with zero API billing cost. The dashed line represents the Pareto frontier.

## 3.3. Failure modes and reliability across scientific tasks

Reliability is an important part of scientific usefulness because a model can fail in different ways. We therefore examined three aspects of model behavior. First, a model may produce an output that cannot be parsed or used. This was measured using output validity, defined as the proportion of responses that could be processed by the task evaluator. Mean invalid output rates are lowest for information extraction and steel property prediction and highest for quantitative molecular property reasoning (Table 1). These failures include invalid JSON, missing or unparseable synthesis plans, and reasoning responses from which the required answer could not be recovered.

The second failure mode is a usable but scientifically incorrect output. For information extraction, the main error is returning a value for a passage that contained no reference value. For 12 of the 23 models, more than 80% of false positive values come from such passages. This pattern also occurs for 10 of the 19 models with mean recall of at least 90% (Fig. S2). The remaining difficulty is therefore often deciding when to return no value rather than finding a value when it is present. For precursor selection, the mean Top-1 accuracy across models is 50.58%, and a matching plan appeared among the first five suggestions in 61.95% of the responses, while 10.78% of the responses contain at least one plan using a precursor outside the allowed list. These results show that a well formatted response could still fail to match the benchmark reference or follow the scientific constraints. For steel yield strength prediction, 99.81% of the outputs can be processed, but as discussed above, none of the zero-shot configurations demonstrates a clear performance advantage over the mean prediction baseline. The main limitation is therefore prediction accuracy rather than output formatting. For both reasoning tasks, performance is weakest on Level 2. Qualitative reasoning accuracy decreases from 79.28% at Level 1 to 65.30% at Level 2 before increasing to 72.27% at Level 3. Quantitative reasoning RMSE increases from 0.88 at Level 1 to 1.13 at Level 2 and is 1.07 at Level 3. These results show that the models are less reliable when they have to reason about the combined effects of several structural changes.

The third aspect is repeatability, which describes whether the same model produces similar results across repeated runs. At the dataset level, output validity is generally stable across repeated runs (Fig. S3A). Scientific performance was also generally stable, with low relative run-to-run variability across tasks (Table S1). Bandgap extraction, steel yield prediction and qualitative molecular property reasoning show particularly low variability, while the remaining tasks show comparatively higher, but still limited, variation across repeated runs (Fig. S3B). Repeatability was also examined at the sample level to determine whether results for the same individual questions remained consistent across repeated runs. The same result is obtained across repeated runs for 96.3% of information extraction samples, 73.6% of precursor selection samples, and 81.5% of qualitative reasoning samples. For steel prediction and quantitative reasoning, the mean variation in predictions across repeated runs is 75.5 MPa and 0.33, respectively. Scientific reliability should therefore be assessed using all three aspects whether the output can be processed, it provides an accurate scientific result, and whether it remains stable across repeated runs.

**Table 1** Mean invalid-output rate across the five scientific tasks. Invalid outputs were responses that could not be parsed or processed by the task-specific evaluator

| Class | Task | Invalid outputs rate (%) |
| --- | --- | --- |
| Generative | Precursor selection | 1.69 |
| Prediction | steel property prediction | 0.19 |
| Reasoning | qualitative molecular property reasoning | 8.95 |
| Reasoning | quantitative molecular property reasoning | 16.39 |
| Information Extraction | Bandgap extraction | 0.23 |

## 3.4. Effect of single-provider constraints on model choice

Researchers may be limited to models from a single-provider because of existing infrastructure, data management requirements, or institutional agreements. We therefore compared the evaluated OpenAI and GLM models across all five tasks to determine when upgrading within the same provider produces a meaningful scientific improvement and to identify the most efficient configuration for each task.

Among the evaluated OpenAI models, GPT 5.5 achieves the highest performance in four of the five tasks, but it was not always the most efficient choice (**Fig. 4**). For qualitative molecular property reasoning, GPT 5 mini achieves nearly the same accuracy at approximately 91% lower cost. In contrast, GPT 5.5 is the only evaluated OpenAI model to exceed 80% Top-5 accuracy for precursor selection, making its higher cost more meaningful for this task. The GLM family shows a different pattern because the best model changed across tasks and newer models do not always perform better (Fig. S4). For precursor selection, moving from GLM 4.7 to the newer GLM 5.2 increases cost by approximately 2.3-fold but reduces Top-5 accuracy from 83.8% to 74.3%. These results show that the evaluated OpenAI models provide several performance-cost choices, whereas the efficient GLM choice is more task-specific.

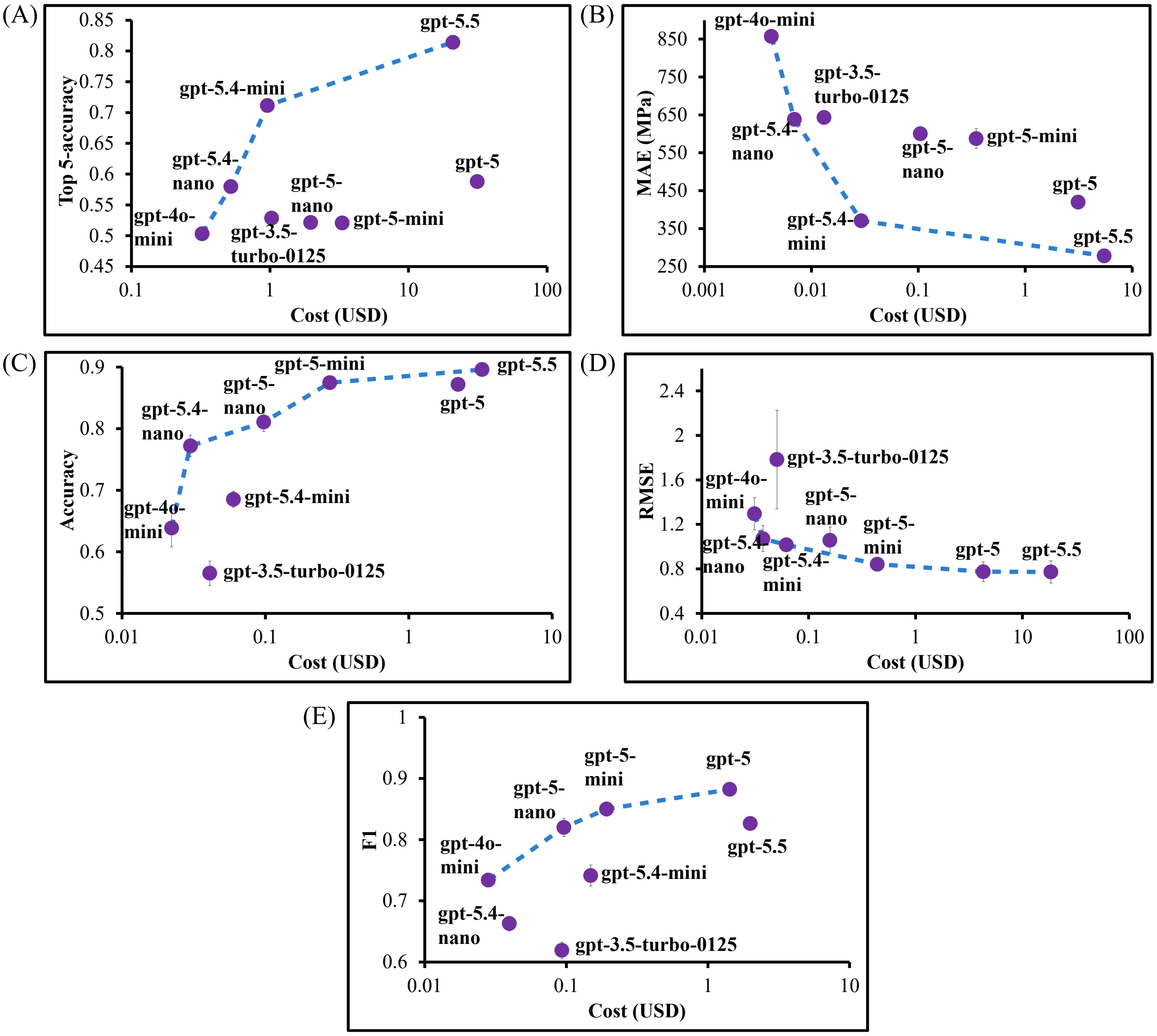

**Fig. 4** Performance-cost trade-offs across OpenAI models for the five scientific tasks. Mean task performance is plotted against mean inference cost on a logarithmic scale for (A) precursor selection for a target inorganic compound (B) steel yield strength prediction from chemical composition , (C) qualitative molecular property reasoning, (D) quantitative molecular property reasoning, and (E) perovskite band gap extraction from scientific text. The tasks represent the extraction, generation, prediction, and reasoning domains, with the reasoning domain containing two tasks. Results are averaged over three independent runs. The dashed line represents the Pareto frontier.

## 3.5. In-context learning selectively changes the preferred configuration

As discussed earlier, the best zero-shot model for steel yield strength prediction performs at approximately the same level as the mean prediction baseline and remains substantially less accurate than task-specific methods. The reasoning models also struggle most when several interacting structural changes had to be considered simultaneously. We therefore evaluated ICL as a targeted intervention to determine whether providing examples could address these scientific limitations and change the preferred performance-cost configuration. ICL was applied to selected models from the zero-shot Pareto frontier for each task because these models represented the best available balance between performance and cost before examples were added.

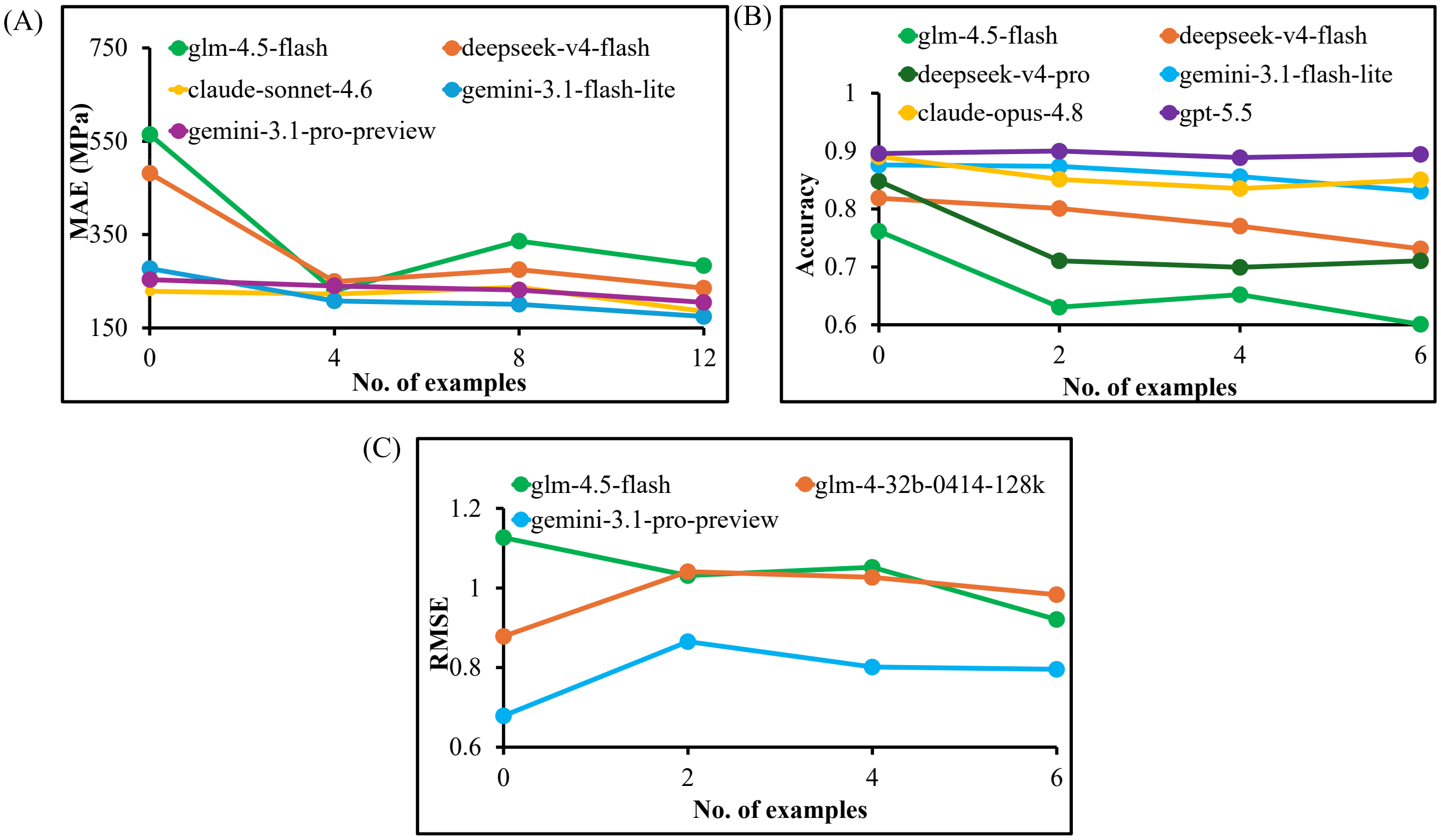

**Fig. 5** Effect of in-context learning on scientific task performance. Performance is shown as a function of example count for models selected from the zero-shot Pareto frontier. (A) MAE for steel yield strength prediction, (B) accuracy for qualitative molecular property reasoning, and (C) RMSE for quantitative molecular property reasoning.

Providing examples improves steel yield strength prediction. With 12 examples, the four models reduce their zero-shot MAE by 18.8–51.2%, and two achieve a lower MAE than the mean-prediction baseline (Fig. 5A). Gemini 3.1 Flash Lite achieves the lowest MAE of 174.4 MPa but remains less accurate than the task-specific results of 95.2–104 MPa. These improvements also change the performance-cost frontier as all zero-shot configurations on the Pareto frontier are replaced by configurations using examples (Fig. 6A). Examples produce little or no improvement for most models in the two molecular reasoning tasks (Fig. 5B,C). In qualitative molecular property reasoning, examples reduce accuracy for every evaluated configuration except GPT 5.5 with two examples, which increases accuracy from 89.6% to 90.0%. Among the quantitative molecular property reasoning configurations, examples reduce RMSE only for GLM 4.5 Flash, from 1.127 under zero-shot prompting to 0.921 with six examples. For both reasoning tasks, zero-shot configurations remain Pareto optimal, although some configurations using examples also enter the combined performance-cost frontiers (Fig. 6B,C).

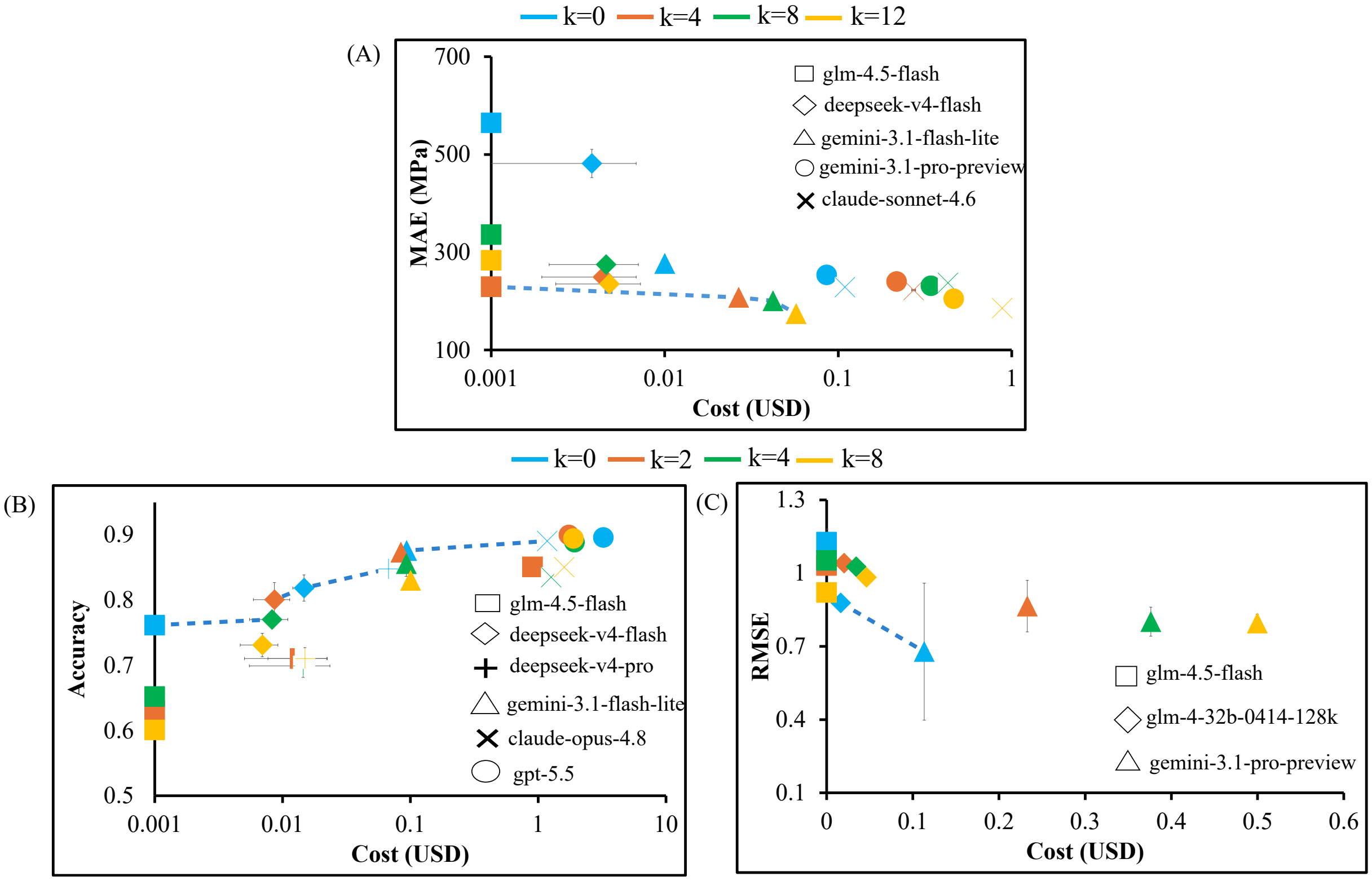

**Fig. 6** Effect of in-context learning on performance-cost Pareto frontiers. Zero-shot and ICL settings are compared for models selected from the zero-shot Pareto frontier. (A) MAE for steel yield strength prediction, (B) accuracy for qualitative molecular property reasoning, and (C) RMSE for quantitative molecular property reasoning, each plotted against inference cost on a logarithmic scale for (A,B) and linear scale for (C). Zero-shot results are averaged over three independent runs for models with non-zero API inference cost and ten independent runs for models with zero API billing cost. ICL results are averaged over five independent runs for every evaluated model at each example count. Dashed lines show the combined Pareto frontier.

## 3.6. Model-specific token use and realized inference cost

All models receive the same prompts within each task, but they record different numbers of input and output tokens. Across the five tasks, Claude Opus 4.8 uses between 18% and 32% more input tokens than Claude Sonnet 4.6. OpenAI reasoning models have the highest output token counts in all five tasks. We therefore examined whether models using more tokens achieve better scientific performance and how token use affects realized inference cost.

Using more tokens does not consistently improve scientific performance (**Fig. 7**A-E). In steel yield prediction, GPT 5.5 and Gemini Flash Lite achieve almost the same MAE, but GPT 5.5 used approximately 81 times more output tokens. A similar pattern is observed for Deepseek and GLM models which generally used fewer output tokens than the OpenAI reasoning models, yet some achieve similar performance. For example, GLM 4.7 achieves an F1 score of 86.5% using approximately 5,800 output tokens, while GPT 5 achieves an F1 score of 88.2% using approximately 242,000 output tokens, about 42 times as many as GLM 4.7 for a 1.7% increase in F1 score. However, token use has a clear effect on cost. A model with a low advertised price per million tokens may still have a relatively high cost per scientific query if it generates more tokens. GPT 5 Nano has lower token prices than GPT 5.4 Nano, but it generates 122 times more output tokens for steel yield prediction and cost approximately 15 times more. Advertised token price may therefore be an imperfect predictor of realized cost. Repeated parts of a prompt can also be charged at a lower price when served from cache. In precursor selection task, Deepseek V4 Flash serves 94.6% of its input from cache, reducing its estimated cost by 78.5%. GPT 5 Nano also serves 87.9% of its input from cache, but its cost decreases by only 3.1% because most of its cost comes from output tokens.

As expected, input token use increases with the number of in-context learning examples for every evaluated model, reaching approximately eight times the zero-shot level at the largest example count (Fig. S5). However, some models generate fewer output tokens after adding ICL examples. In qualitative molecular property reasoning, two examples reduce GPT 5.5 output token use by 59%, while accuracy increases slightly from 89.6% to 90.0%. For Gemini Flash Lite, output token use decreases by 30%, while accuracy decreases slightly from 87.6% to 87.4%. Deepseek V4 Flash uses 54% fewer output tokens, while accuracy decreases from 81.9% to 80.1%. Fewer output tokens therefore do not consistently improve or reduce performance. They do, however, lower cost. GPT 5.5 cost decreases by 46%, Gemini Flash Lite cost decreases by 10%, and Deepseek V4 Flash cost decreases by 41%. For Deepseek, the cache discount also reduces the cost of the additional input tokens. These lower costs allow some ICL configurations to remain Pareto optimal even when their performance is slightly lower than their zero-shot configurations.

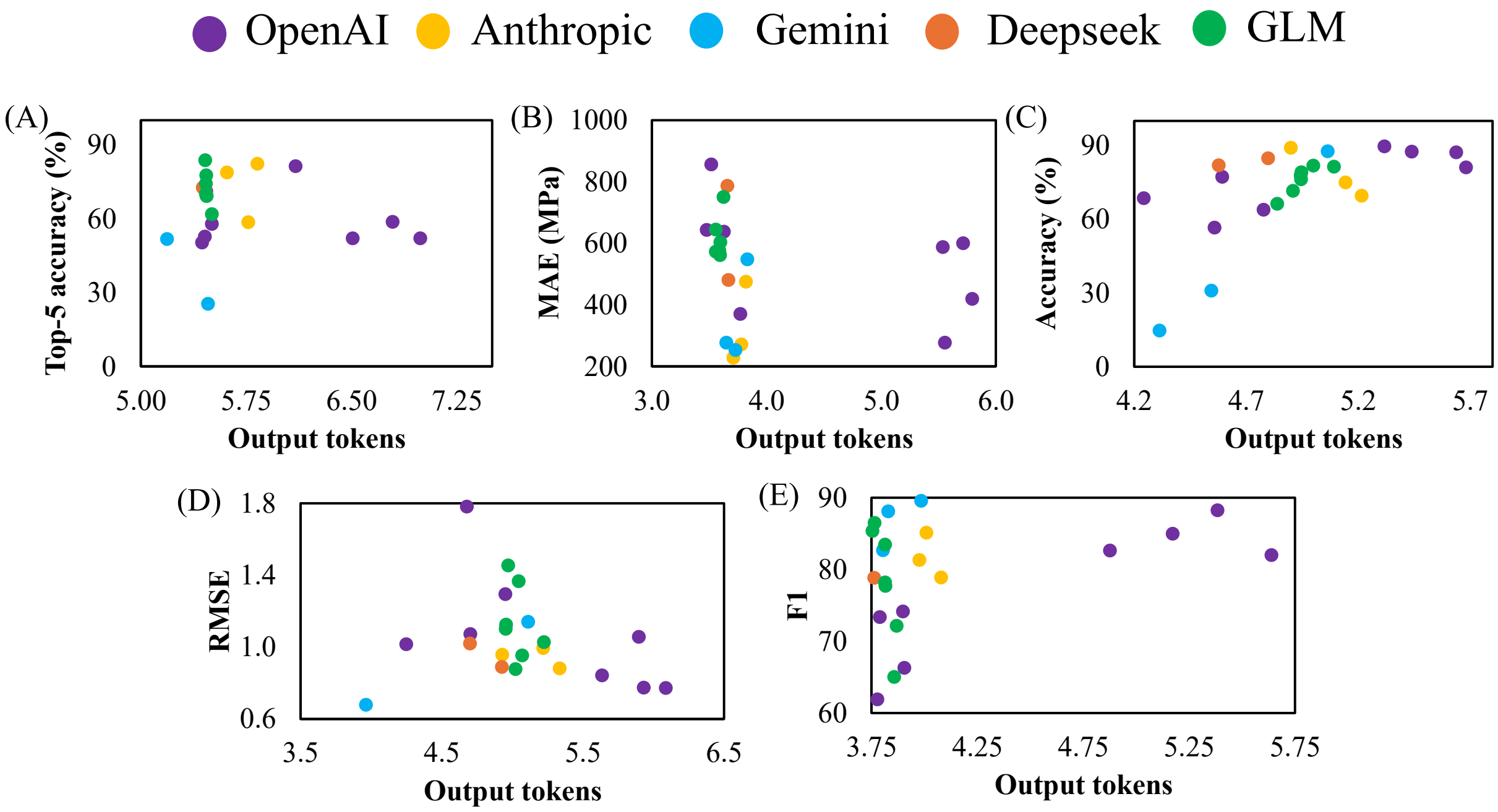

**Fig. 7** Relationship between output token use and scientific performance across the five zero-shot tasks. Mean task performance is plotted against mean total output-token use on a logarithmic scale. Panels show (A) precursor selection using top-5 accuracy, (B) steel yield strength prediction using mean absolute error (MAE), (C) qualitative molecular property reasoning using accuracy, (D) quantitative molecular property reasoning using root mean square error (RMSE), and (E) perovskite band gap extraction using F1 score.

## 3.7. Dynamic performance-cost leaderboard

The evaluation results are integrated into the Ai4Science web based dynamic leaderboard to track the performance-cost Pareto front of LLMs in materials science and chemistry tasks as the model landscape evolves. By incorporating updated model prices, newly released model versions, and additional tasks and benchmarks, the leaderboard enables analysis of how model performance, inference cost, and Pareto status change over time, providing a continuously updated view of performance-cost trade-offs across scientific applications.

# 4. Conclusion

The study shows that model selection is not simply a matter of choosing the model with the highest overall score. Scientific adequacy is the first requirement. When general purpose LLMs do not provide a meaningful advantage over established task-specific approaches, using an LLM is not justified merely because one is available. Once an acceptable level of scientific performance is reached, the performance cost Pareto frontier provides a practical basis for identifying the least costly suitable configuration. Where low-cost models already reach this level, further expenditure can produce diminishing returns in the primary task score. Premium configurations may nevertheless justify their cost through greater output validity, repeatability or adherence to scientific constraints. These factors can be more important than a small improvement in the primary metric when model outputs are incorporated into scientific workflows. The significance of COSTA lies in connecting heterogeneous scientific tasks, task-specific evaluation, response reliability, token use, prompting strategy, and realized inference cost within one framework. This integration reveals that model price, token consumption, and scientific performance are related in model and task-specific ways rather than through a universal scaling relationship. Prompting is therefore not simply an upgrade applied uniformly across models. It is a configuration variable that can move the performance-cost frontier when it addresses a specific task limitation but can also increase cost without improving scientific utility. COSTA complements capability-focused benchmarks by translating evaluation results into evidence that supports practical and scientifically informed model selection. Future work will extend COSTA to local and fine-tuned models, and agentic workflows. It will also examine practical factors such as latency and the consequences of different types of errors. The dynamic leaderboard will be updated as new models, prices, prompting approaches, tasks, and benchmarks become available. This will keep the comparisons current, clear and reproducible.

# Author contributions

S. K. F. conceptualized the study, developed the methodology and benchmark, performed the model evaluation, curated and analyzed the data, conducted the investigation, prepared the visualizations, and wrote and revised the manuscript. K. L. supervised the project, provided conceptual guidance, acquired funding and resources, validated the work, and reviewed the final manuscript.

# Competing interests

The authors declare no competing interests.

# Data availability

The evaluation code, complete prompts, ICL demonstrations, model and API configurations, response-parsing procedures, per-run results, and aggregated performance, validity, token-use, and cost data are publicly available at https://gitlab.com/syeda.fatima1/ai4science_leaderboard. The dynamic COSTA performance–cost leaderboard is available at https://ai4science-leaderboard-b4c4b7.gitlab.io/.

# Acknowledgments

The research was supported by funding from King Abdullah University of Science and Technology (KAUST).

**Table S1** Run-to-run variability in output validity and scientific task performance. Output validity variation is reported as the within-model standard deviation across repeated runs. Relative performance variability is the performance standard deviation expressed relative to the mean task performance.

| Class | Task | Output validity variation across runs, SD (%) | Relative performance variability (%) |
| --- | --- | --- | --- |
| Generative | Precursor selection | 0.3 | 2.8 |
| Prediction | steel property prediction | 0.1 | 1.5 |
| Reasoning | qualitative reasoning | 0.6 | 2.0 |
| Reasoning | quantitative reasoning | 1.2 | 3.6 |
| Information Extraction | Bandgap extraction | 0.2 | 1.0 |

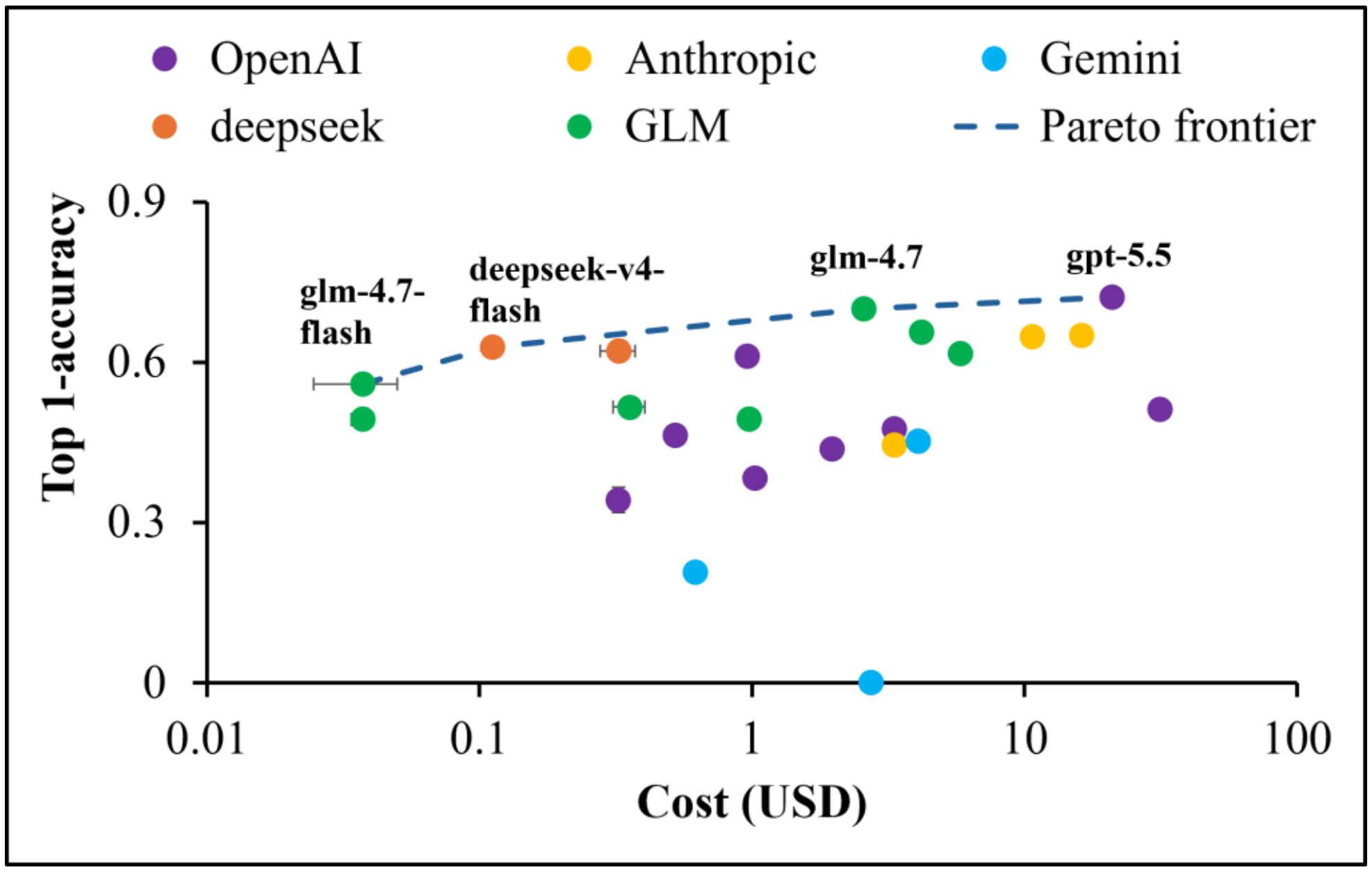

**Fig. S1** Performance-cost trade-offs across models and providers for the five scientific tasks. Mean task performance is plotted against mean inference cost on a logarithmic scale for (A) precursor selection for a target inorganic compound (B) steel yield strength prediction from chemical composition, (C) qualitative molecular property reasoning, (D) quantitative molecular property reasoning, and (E) perovskite band gap extraction from scientific text. The tasks represent the extraction, generation, prediction, and reasoning domains, with the reasoning domain containing two tasks. Results are averaged over three independent runs for models with non-zero API inference cost and ten independent runs for models with zero API billing cost. The dashed line represents the pareto frontier.

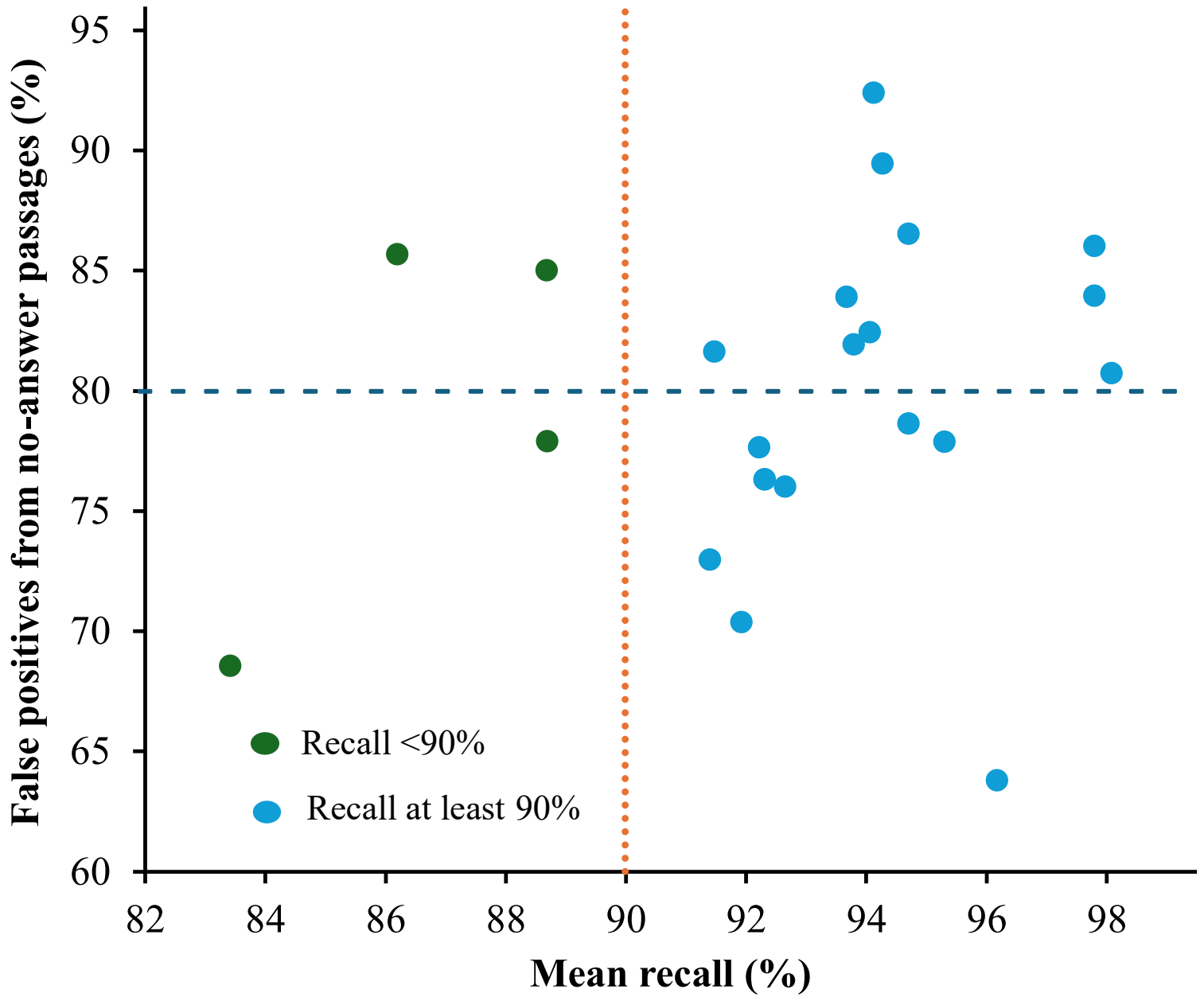

**Fig. S2** Detailed analysis of usable but scientifically incorrect outputs. Mean recall versus the proportion of false-positive values originating from passages with empty reference answers.

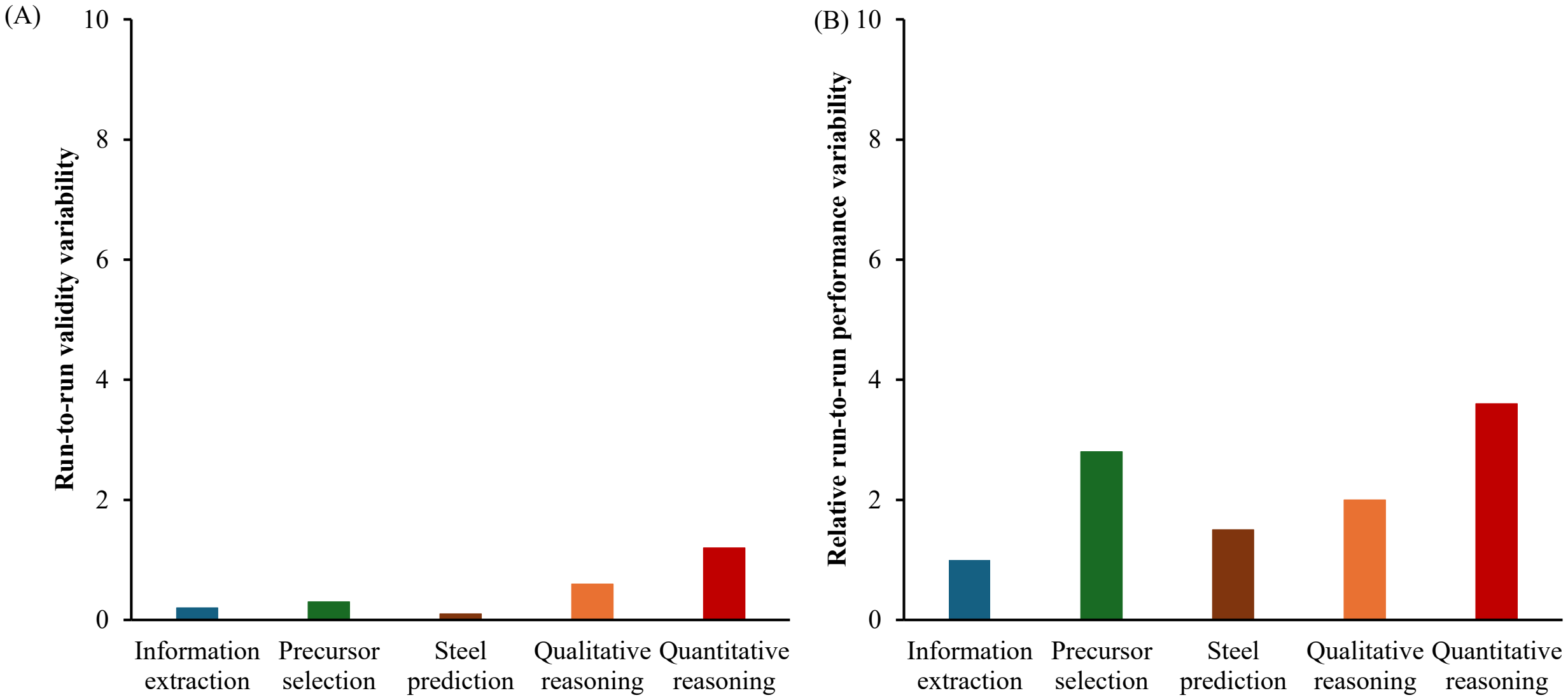

**Fig. S3** Run-to-run variability across five scientific tasks. (A) Mean within-model standard deviation of output validity across repeated runs. (B) Mean relative within-model standard deviation of task performance across repeated runs

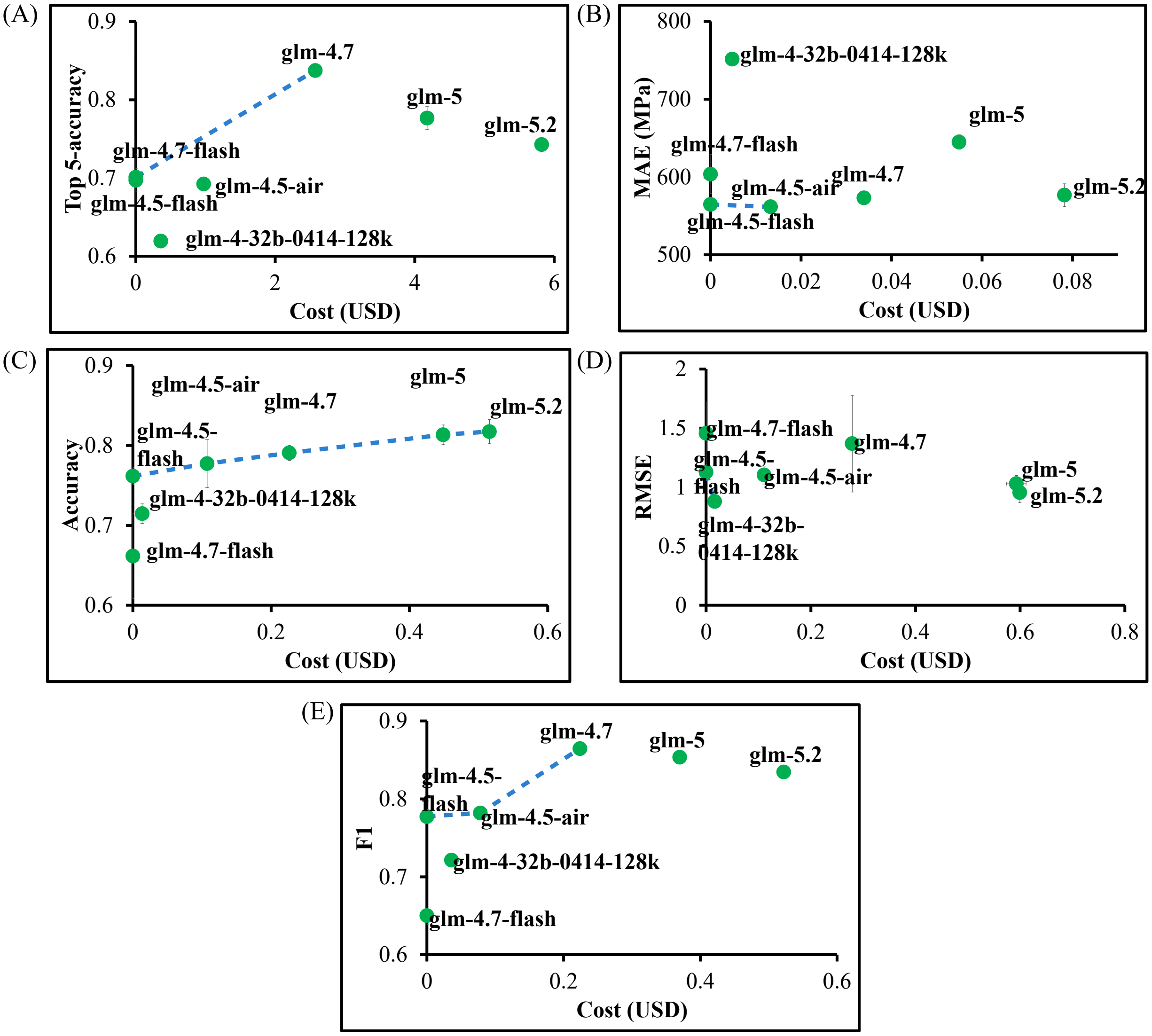

**Fig. S4** Performance-cost trade-offs across GLM models for the five scientific tasks. Mean task performance is plotted against mean inference cost on a logarithmic scale for (A) precursor selection for a target inorganic compound (B) steel yield strength prediction from chemical composition , (C) qualitative molecular property reasoning, (D) quantitative molecular property reasoning, and (E) perovskite band gap extraction from scientific text. The tasks represent the extraction, generation, prediction, and reasoning domains, with the reasoning domain containing two tasks. The dashed line represents the pareto frontier.

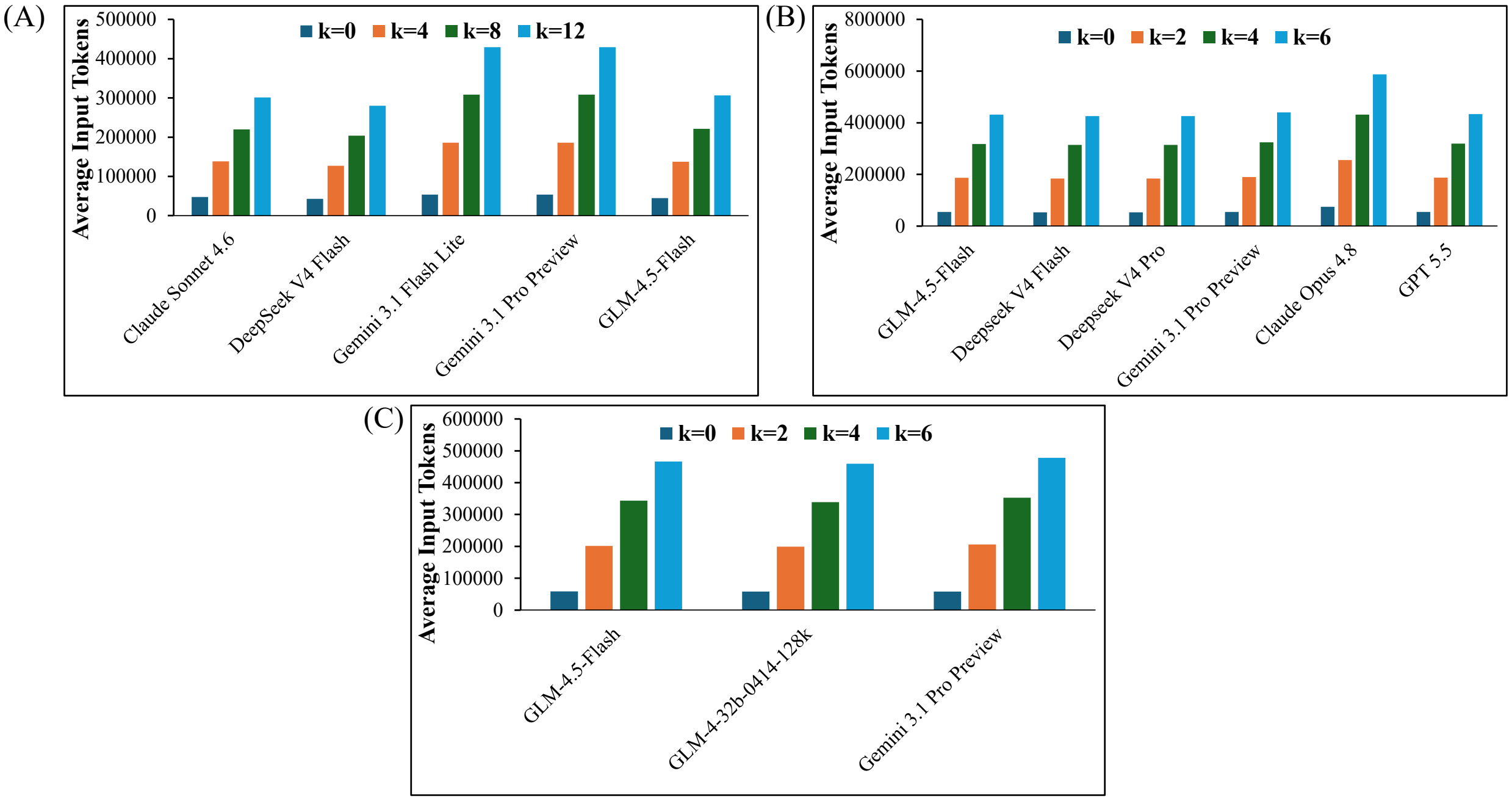

**Fig. S5** Effect of the number of in-context examples on input-token use. Mean input-token use is shown for models evaluated on (A) steel yield strength prediction at $k = 0$, 4, 8, and 12; (B) qualitative molecular property reasoning at $k = 0$, 2, 4, and 6; and (C) quantitative molecular property reasoning at $k = 0$, 2, 4, and 6.